# Orientation-dependent interfacial ferroelectricity coupled to superconductivity at $LaAlO_3/KTaO_3$ interfaces

M.D. Dong[1, 2, 3†], M. Qin[4†], J.D. Xu[5†], X.X. Yang[5], X.B. Cheng[1, 2, 3], Q.M. Chen[1, 2, 3], M. Zhang[4], X. Gu[5*], Y.W. Xie[4*], J. Wu[1, 2, 3*]

[1]*Department of Physics, School of Science, Westlake University, Hangzhou 310024, China*

[2]*Research Center for Industries of the Future, Westlake University, Hangzhou 310024, China*

[3]*Key Laboratory for Quantum Materials of Zhejiang Province, School of Science, Westlake University, Hangzhou, 310024, China*

[4]*School of Physics, Zhejiang University, Hangzhou 310027, China*

[5]*Department of Physics, School of Science, Ningbo University, Ningbo 315211, China*

[†]*These authors contributed equally to this work.*

[*]*Author to whom correspondence should be addressed: guxiao@nbu.edu.cn; ywxie@zju.edu.cn; wujie@westlake.edu.cn*

# Abstract

The coexistence and coupling of ferroelectricity and superconductivity may give rise to superconducting states with broken inversion symmetry, while the softening of polar optical phonon modes may enhance electron–phonon coupling and thereby promote superconductivity. Here, we report evidence for electric polarization in both $LaAlO_3/KTaO_3(110)$ [LAO/KTO(110)] and LAO/KTO(111) interfaces, revealed by second-harmonic generation (SHG), piezoresponse force microscopy (PFM), and scanning transmission electron microscopy (STEM). More importantly, the polarization can be switched by a local electric field applied through the PFM tip, accompanied by a simultaneous hysteretic modulation of the electrical resistance. These observations are consistent with the presence of ferroelectric order at the LAO/KTO(110) and LAO/KTO(111) interfaces. In contrast, LAO/KTO(100) exhibits only a weak SHG signal and no detectable polarization switching under the same conditions, suggesting that its SHG response likely originates from interfacial inversion-symmetry breaking rather than ferroelectricity. The striking orientation dependence of ferroelectricity mirrors that of interfacial superconductivity, which emerges in LAO/KTO(110) and LAO/KTO(111) but remains undetected in LAO/KTO(100), suggesting an intimate connection between ferroelectricity and superconductivity at $KTaO_3$ interfaces.

# Introduction

Ferroelectricity and metallicity are often regarded as competing orders because mobile carriers tend to screen the dipolar interactions required for long-range polar coherence. However, Anderson and Blount proposed that a polar structural instability can survive in a conductor when the polar distortion is sufficiently decoupled from low-energy electronic excitations[1]. Subsequent discoveries of polar metals and ferroelectric metals have established that electrical polarity and metallic conduction can indeed coexist[2–6]. Moreover, through geometric design, interfacial reconstruction, and strain engineering, electrical polarization can be induced in materials whose bulk phases are nonpolar[4,7,8]. These advances have broadened our understanding of the interplay between polarity and conductivity while opening avenues toward multifunctional electronic states and devices[9,10].

These developments raise an intriguing question: can polarity coexist with, or even couple to, superconductivity[11,12]? In principle, a soft ferroelectric phonon mode can favor Cooper pairing because phonon softening can enhance electron–phonon coupling and polar fluctuations[13–16]. Ferroelectric instability may therefore promote superconductivity under appropriate conditions, while the coupling between superconductivity and ferroelectric polarization offers the possibility of electrically controlling the superconducting state[12]. In addition, strong coupling between charge carriers and polar lattice distortions may lead to polaron formation[17–19] and potentially contribute to pairing. Experimental exploration of these possibilities, however, has been limited by the scarcity of material systems in which robust ferroelectricity and superconductivity coexist.

$KTaO_3$ (KTO)-based interfaces provide a promising platform for investigating the interplay between ferroelectricity and superconductivity. Bulk KTO is a quantum paraelectric characterized by a large dielectric susceptibility and low-energy transverse optical phonon modes[20–22]. When carriers are introduced by ionic-liquid gating or by interfacial charge transfer from an adjacent insulating layer, a two-dimensional electron gas can form at the KTO surface or interface[23–27]. Remarkably, superconductivity at KTO-based interfaces exhibits a pronounced crystallographic-orientation dependence. For example, when an amorphous $LaAlO_3$ (LAO) layer is deposited on KTO, LAO/KTO(111) and LAO/KTO(110) become superconducting, whereas LAO/KTO(100) remains nonsuperconducting[25–29]. Understanding this striking orientation dependence is therefore central to identifying the pairing mechanism in KTO-based interfaces. It has been attributed to an inversion-symmetry-breaking transverse optical phonon that mediates pairing through interorbital interactions[28,30,31]. Angle-resolved photoemission spectroscopy measurements on LAO/KTO have further revealed orientation-dependent electron–phonon coupling whose strength correlates with the superconducting transition temperature[32]. More recently, surface-specific, symmetry-sensitive nonlinear optical spectroscopy identified a highly anisotropic surface phonon resonance near 107 meV in KTO and KTO-based heterointerfaces, with the polarity of this mode strongly dependent on crystallographic orientation[33]. Together, these observations point to an intimate connection among crystallographic orientation, polar lattice dynamics, and interfacial superconductivity, and raise the possibility that ferroelectric order may play an important role in this relationship. In our previous work, we found compelling evidence for ferroelectricity at the LAO/KTO(111) interface and demonstrated that ferroelectric poling can nonvolatilely modulate superconductivity[34]. Complementary electrostatic-gating experiments have indicated that ferroelectric polarization develops in the KTO substrate as well below approximately 50 K and is accompanied by enhanced superconductivity[35]. These findings establish a close coupling between ferroelectricity and superconductivity at the (111) interface and motivate a systematic comparison across different crystallographic orientations. Here, we investigate interfacial ferroelectricity in LAO/KTO heterostructures with different orientations and examine its relationship with superconductivity using second-harmonic generation (SHG), piezoresponse force microscopy (PFM), scanning transmission electron microscopy (STEM), and electrical transport measurements. Our comparison establishes that interfacial ferroelectricity and superconductivity share the same orientation dependence, linking the polar response to superconductivity of KTO-based interfaces.

# Results

## Orientation-dependent superconductivity, carrier density and mobility

To characterize the transport properties and superconductivity, we compare 10-nm-thick amorphous LAO films deposited on KTO(100), KTO(110), and KTO(111) substrates under identical growth conditions. The as-grown films were patterned into Hall bars for transport measurements (see Methods for details). The crystal structures of the KTO(100), KTO(110), and KTO(111) planes are illustrated in Fig. 1a. The temperature dependence of the sheet resistance at low temperatures (Fig. 1b) is consistent with previous reports[25–29]: LAO/KTO(111) and LAO/KTO(110) exhibit superconducting resistive transitions with midpoint temperatures ($T_c$) of approximately 1.8 and 0.8 K, respectively, whereas LAO/KTO(100) remains metallic with no detectable superconducting transition down to 0.1 K. Hall measurements reveal carrier densities of the same order of magnitude for all three orientations, while the electron mobility is consistently highest in LAO/KTO(100) (Fig. 1c, d). Thus, the nonsuperconducting LAO/KTO(100) interface hosts the most mobile electron gas, showing that neither carrier density nor normal-state mobility alone explains the pronounced orientation dependence of $T_c$.

## Inversion-symmetry breaking revealed by SHG measurements

To investigate the possible role of ferroelectric order, we first employed second-harmonic generation (SHG) to probe LAO/KTO interfaces with three different crystallographic orientations. SHG is a sensitive probe of inversion-symmetry breaking, which is a prerequisite for the emergence of ferroelectricity[36,37]. A finite SHG response is observed for all three orientations over the temperature range from 4 to 300 K (Fig. 1f). In each case, the SHG intensity exhibits a quadratic dependence on the incident laser power (Fig. 1e), as expected for a second-order nonlinear optical process[36]. Moreover, the SHG signals persist from room temperature down to 4 K (Fig. 1f), the lowest temperature accessible in our setup, with only weak temperature dependence. These observations indicate that the inversion-symmetry-broken state is robust against thermal fluctuations and persists into the low-temperature ground state.

The polarization dependence of the SHG signal further reveals the corresponding polar symmetries (Fig. 1g–i). The response of LAO/KTO(100) is well described by the polar point group $m$, with the electric polarization lying in the (100) plane. The responses of LAO/KTO(110) and LAO/KTO(111) are also consistent with the polar point group $m$, with the electric polarization oriented along the [110] direction. These results demonstrate inversion-symmetry breaking at LAO/KTO interfaces for all three orientations, while the SHG amplitude exhibits a pronounced orientation dependence, being strongest for LAO/KTO(111) and weakest for LAO/KTO(100). Details of the fitting procedure and symmetry analysis are provided in the Supplementary Information.

## Orientation-dependent switchability of electric polarization

Inversion symmetry is intrinsically broken at both the LAO/KTO interface and the LAO surface, which can contribute to the observed SHG response. Such structural inversion-symmetry breaking, however, is not expected to be reversible under an external electric field. By contrast, ferroelectric polarization is characterized by its switchability under an applied electric field. This distinction therefore provides a direct means to discriminate ferroelectricity from non-switchable interfacial or surface inversion-symmetry breaking. We thus employed switching-spectroscopy piezoresponse force microscopy (SS-PFM) to probe the electric-field switchability of the polarization (Fig. 2). All SS-PFM measurements described below were performed in a closed chamber filled with $N_2$ gas to minimize the influence of ambient water molecules, which can lead to the formation and migration of $H^+$ and $OH^-$ ions under an applied electric field and thereby introduce electrochemical artifacts into the PFM response[38].

In response to the voltage applied through the PFM tip, LAO/KTO(110) and LAO/KTO(111) exhibit characteristic butterfly-shaped amplitude loops accompanied by approximately 180° phase reversals (Fig. 2b, c). Such hysteretic electromechanical responses are characteristic signatures of ferroelectric polarization switching. In stark contrast, the LAO/KTO(100) interface shows a negligible response to the applied electric field (Fig. 2a). The pronounced orientation dependence therefore provides strong evidence for switchable ferroelectric polarization in LAO/KTO(110) and LAO/KTO(111), but not in LAO/KTO(100).

PFM hysteresis can, in principle, also be mimicked by extrinsic effects such as charge trapping[39–41], surface electrochemistry[38], oxygen-vacancy migration[42], or field-induced electromechanical responses[43]. These mechanisms, however, are unlikely to be the dominant origin of the observed contrast. All three heterostructures were prepared under identical growth conditions and measured under the same experimental environment, yet a pronounced switching response is observed only for LAO/KTO(110) and LAO/KTO(111), while it is essentially absent in LAO/KTO(100). This strong orientation selectivity is difficult to reconcile with a predominantly extrinsic origin and instead supports the assignment of the PFM response in LAO/KTO(110) and LAO/KTO(111) to intrinsic ferroelectric polarization.

This conclusion is further supported by the local creation and erasure of ferroelectric domains through polarization switching with the PFM tip. By applying tip biases of ±10 V for LAO/KTO(110) and ±6 V for LAO/KTO(111), we patterned concentric-square ferroelectric domains in both LAO/KTO(110) (Fig. 2e, h) and LAO/KTO(111) (Fig. 2f, i). In contrast, LAO/KTO(100) shows no detectable domain contrast even when the tip bias is increased to ±40 V (Fig. 2d, g). This pronounced orientation-dependent switching behavior provides further compelling evidence for switchable ferroelectric polarization in LAO/KTO(110) and LAO/KTO(111), but not in LAO/KTO(100).

## Non-volatile modulation of (super)conducting state by ferroelectric poling

To study the coupling between the ferroelectric polarization and the electronic ground state, we monitor the four-terminal resistance during the poling process of ferroelectricity in a designated area on the Hall bar while ramping the tip bias voltage (Fig. 3a). The resistance of LAO/KTO(100) remains nearly unchanged throughout a complete bias cycle between ±100 V (Fig. 3b). In contrast, the resistances of LAO/KTO(110) and LAO/KTO(111) manifest pronounced hysteretic loops during poling. Corresponding to positive and negative bias voltage, two saturated states emerge with the ratio between the high and low resistance states being almost five orders of magnitude (Fig. 3c, d). Consequently, for LAO/KTO(110) and LAO/KTO(111), their low-resistance state undergoes a superconducting transition whereas their high-resistance state remains resistive down to the base temperature (Fig. 3e–h). These results demonstrate non-volatile switching between superconducting and resistive states through ferroelectric poling.

## Interfacial atomic displacements

Ferroelectric polarization is generally associated with relative atomic displacements between positively and negatively charged sublattices. We therefore employed atomic-resolution integrated differential phase-contrast scanning transmission electron microscopy (iDPC-STEM) to resolve the interfacial atomic structures and identify the microscopic origin of the ferroelectric polarization (Fig. 4). The interfacial lattice structure is highly sensitive to electron-beam irradiation and rapidly becomes amorphous as the accumulated electron dose increases. This constraint requires the use of a low electron dose and short exposure times, inevitably limiting the signal-to-noise ratio and spatial resolution of the STEM images. All images presented in Fig. 4 were acquired before any detectable irradiation-induced structural degradation.

For LAO/KTO(100), the LAO overlayer is amorphous, and consequently no crystalline LAO lattice is resolved in the STEM image. The KTO lattice largely retains the bulk perovskite structure, except within an approximately one-unit-cell-thick region immediately adjacent to the LAO/KTO interface (Fig. 4a). This structurally reconstructed interfacial layer may account for the SHG response observed in LAO/KTO(100), and its formation is likely influenced by unavoidable interfacial cation interdiffusion. To characterize the interfacial composition, we performed atomic-resolution energy-dispersive X-ray spectroscopy (EDX), which reveals an interdiffused region approximately one unit cell thick, dominated by La incorporation into KTO. Oxygen K-edge electron energy-loss spectroscopy (EELS) further indicates reduced oxygen content near the interface relative to bulk KTO (Supplementary Fig. 1 in the Supplementary Information). Despite these interfacial modifications, no resolvable polar atomic displacement is observed in LAO/KTO(100), either near the interface or deeper within the KTO. These observations suggest that interfacial inversion-symmetry breaking and cation interdiffusion alone are insufficient, in this system, to establish long-range ferroelectric order.

In contrast, both LAO/KTO(110) and LAO/KTO(111) exhibit clear displacements of the K ions along the crystallographic [110] direction (Fig. 4b, c). The displacement is largest near the interface and decreases rapidly with increasing distance into the KTO substrate. Concomitantly, oxygen deficiency is also most pronounced in the vicinity of the interface and gradually diminishes toward the KTO bulk. To quantify the spatial extent of the polar distortion, we define $t_{dp}$ as the depth over which the atomic displacement remains resolvable above the experimental noise floor. We obtain $t_{dp} \approx 0.9$ nm for LAO/KTO(110) and $t_{dp} \approx 1.6$ nm for LAO/KTO(111). Remarkably, comparison of $T_c$ and $t_{dp}$ across the three crystallographic orientations reveals a correlation between these two quantities (Fig. 4d), providing further evidence for an intimate connection between interfacial ferroelectricity and superconductivity.

## Density functional theory calculation for modeling of atomic displacement

To elucidate the origin of ferroelectricity, we investigated the LAO/KTO(111) heterointerface as a representative example. First-principles density functional theory calculations were performed based on slab models composed of vacuum region, pure LAO layers, transition region, and KTO layers (Fig. 5a). Specifically, the transition region consists of one LAO atomic layer and six KTO atomic layers.

To explore the structural evolution triggered by oxygen vacancies within the interfacial transition region, twelve structural models were constructed for interface simulation. Four oxygen vacancy concentrations of 16.7%, 33%, 50%, and 66% were assigned to the LAO layer, defined as configuration types A, B, C, and D, respectively. For the six-layer KTO subsystem, three gradient vacancy distribution modes were established, in which the oxygen vacancy concentration rises layer-by-layer from initial values of 16.7%, 33%, and 50% to a maximum of 100%, corresponding to types 1, 2, and 3. Combining the above two situations, twelve configurations are labeled (A-1, A-2, A-3, B-1, B-2, B-3, C-1, C-2, C-3, D-1, D-2, and D-3). For instance, model A-1 represents the configuration with a 16.7% oxygen vacancy concentration in the LAO layer and a gradually increased vacancy concentration ranging from 16.7% to 100% across the six KTO layers.

All twelve constructed structural models were fully geometrically relaxed, and their optimized configurations were systematically analyzed. The results reveal considerable local displacements of both K and Ta ions in the interfacial region. As displayed in Fig. 5b, the ionic displacement magnitude of type-B generally declines with increasing distance from the interface, demonstrating that the interfacial structural distortion is predominantly governed by the local coordination environment. (All 12 configurations are shown in Supplementary Fig. 2 of Supplementary Information).

To clarify the intrinsic origin of cation displacement, layer-resolved oxygen Bader charge analysis was performed to characterize the interfacial electrostatic environment. The oxygen Bader charge presents an obvious gradient distribution across the LAO/KTO interface, as illustrated in Fig. 5c, and gradually converges to a stable value with increasing distance from the interface. Such charge inhomogeneity is closely correlated with the oxygen vacancy distribution at the interface.

In ideal perovskite KTO, K cations occupy A-sites with a twelve-fold cuboctahedral oxygen coordination, while Ta cations reside at B-sites within compact six-fold $TaO_6$ octahedral frameworks. The spacious twelve-coordinated oxygen cage endows K ions with weak structural confinement. The relatively long K-O bonds exhibit dominant ionic characteristics with low bonding strength, rendering K ions susceptible to displacement under asymmetric electrostatic fields. The introduction of the hetero-interface and oxygen vacancies breaks the structural symmetry of the K-centered coordination cage, inducing imbalanced oxygen distribution and electrostatic potential gradients. Driven by this interfacial asymmetry, K ions are significantly displaced from their ideal lattice positions toward regions of higher electron density and more negative electrostatic potential. The displacement direction is governed jointly by the asymmetric potential and the anisotropy of optical phonon modes dictated by the lattice symmetry. In the present case, the K-ion displacement is preferentially oriented along the [110] crystallographic direction of KTO.

In contrast, Ta ions are tightly confined by rigid $TaO_6$ octahedra with shorter and stronger covalent Ta-O bonds. Off-centering displacement of Ta ions requires synchronous distortion of multiple Ta-O bonds and severe octahedral structural rearrangement, which costs considerable structural energy. Therefore, Ta ions exhibit much smaller displacement amplitudes compared with K ions. Consistent with the above tendency, the ionic displacement projected along the [110] crystallographic direction also decreases layer by layer away from the interface, as summarized in Fig. 5b.

## Discussion

Interfacial ferroelectricity is observed in LAO/KTO(111) and LAO/KTO(110), but remains undetected in LAO/KTO(100), as established by a combination of SHG, PFM, STEM, and electrical transport measurements. More importantly, both the strength and spatial extent of the ferroelectric polarization exhibit a pronounced orientation dependence that closely correlates with that of interfacial superconductivity. Ferroelectricity and superconductivity are further shown to be strongly coupled, such that nonvolatile modulation of the ferroelectric polarization can effectively switch superconductivity on and off. First-principles calculations indicate that the interfacial ferroelectricity is associated with an asymmetric oxygen distribution and electrostatic potential gradient, which together drive distortions of the $TaO_6$ octahedra. These findings support a possible scenario[44] in which ferroelectric soft phonon modes enhance the pairing interaction and thereby promote interfacial superconductivity. Our results therefore motivate further spectroscopic and theoretical investigations into the role of ferroelectric soft phonons in KTO-based interfacial superconductivity.

# Methods

## Film synthesis and device fabrication

A 248-nm KrF excimer laser with a fluence of 0.7 $J/cm^2$ and a repetition rate of 10 Hz was used to deposit 10 nm thick amorphous $LaAlO_3$ films on KTO(100), KTO(110) and KTO(111) substrates by pulsed-laser deposition. The substrate temperature was maintained at 300 °C in a mixed atmosphere of $1 \times 10^{-5}$ mbar $O_2$ and $1 \times 10^{-7}$ mbar $H_2O$ vapor. Samples for transport were patterned into Hall bars by ultraviolet lithography and lift-off before film deposition. The channel width was 20 μm and the separation between longitudinal voltage contacts was 100 μm.

## Scanning transmission electron microscopy (STEM)

Cross-sectional lamellae approximately 30 nm thick were prepared using a dual-beam focused-ion-beam instrument (Helios 5 UX, Thermo Fisher Scientific). Atomic-resolution integrated differential phase-contrast STEM (iDPC-STEM) images were acquired using a double-aberration-corrected spectra ultra microscope operated at 300 KV. Chemical composition mapping was performed with an Ultra X EDS detector, and oxygen K-edge EELS was acquired with a Gatan GIF Continuum K3 HR/1069 HR system.

## Piezoresponse force microscopy (PFM)

PFM measurements were performed at room temperature using a Cypher ES environmental atomic force microscope (Oxford Instruments) under a dry $N_2$ atmosphere. The dry $N_2$ environment was used to suppress water-mediated surface electrochemical effects. Switching-spectroscopy loops were acquired in dual AC resonance-tracking mode using a triangular DC waveform at 0.025 Hz. Ferroelectric domains were written by scanning a conductive tip over designated areas under fixed DC biases. During *in situ* domain writing, the resistance of the patterned area was monitored using a Keithley 2450 with a DC excitation current of 10 nA in the high-resistance state and 100 nA in the low-resistance state.

## Electrical transport measurements

Transport measurements from 1.8 to 300 K were performed using a PPMS DynaCool 12 T system (Quantum Design), while measurements below 1.8 K were conducted using a dilution-refrigerator insert with a base temperature of 100 mK. Hall resistance was measured over magnetic fields from −3 to +3 T and antisymmetrized prior to the extraction of carrier density and Hall mobility.

## Second-harmonic generation (SHG) measurements

SHG measurements were performed in reflection geometry using a WITec Alpha300RAS confocal microscope with a 1064 nm laser (NPI Rainbow1064 OEM). The incident beam passed through a linear polarizer and a half-wave plate before reaching the sample at nominally normal incidence. The generated 532 nm SHG signal was analyzed in two orthogonally polarized output channels, $I_x^{\mathrm{SHG}}$ and $I_y^{\mathrm{SHG}}$, defined as parallel and perpendicular, respectively, to the reference polarizer axis. For polarization-dependent measurements, the half-wave plate was rotated in 5° increments over a full 0°–180° range. Temperature-dependent SHG measurements were performed from 4 to 300 K using a cryogenic optical stage.

## Data availability

The data that support the findings of this study are available from the corresponding authors upon reasonable request.

## Acknowledgements

We acknowledge the assistance provided by the Instrumentation and Service Center for Physical Sciences and the Westlake Center for Micro/ Nano Fabrication at Westlake University.

## Funding

This work was supported by National Key R&D Program of China (2023YFA1406400 and 2024YFA1408102), the National Natural Science Foundation of China (No. 12674170, 12534005, 12325402, 12504226, 1260040042), and the Postdoctoral Fellowship Program of CPSF (No. GZC20261870).

## Author contributions

M.Q., M.Z. and Y.W.X. performed film synthesis and lithography. M.D.D. and X.B.C. performed STEM, SHG, PFM and electrical transport measurements. J.D.X., X.X.Y. and X.G. performed first-principle calculations. Q.M.C. contributed to the analysis of STEM data. J.W. led the data analysis and interpretation.

## Competing interests

The authors declare no competing interests.

## Additional information

Supplementary Information is available in the online version of the paper. Correspondence and requests for materials should be addressed to X.G., Y.W.X. and J.W.

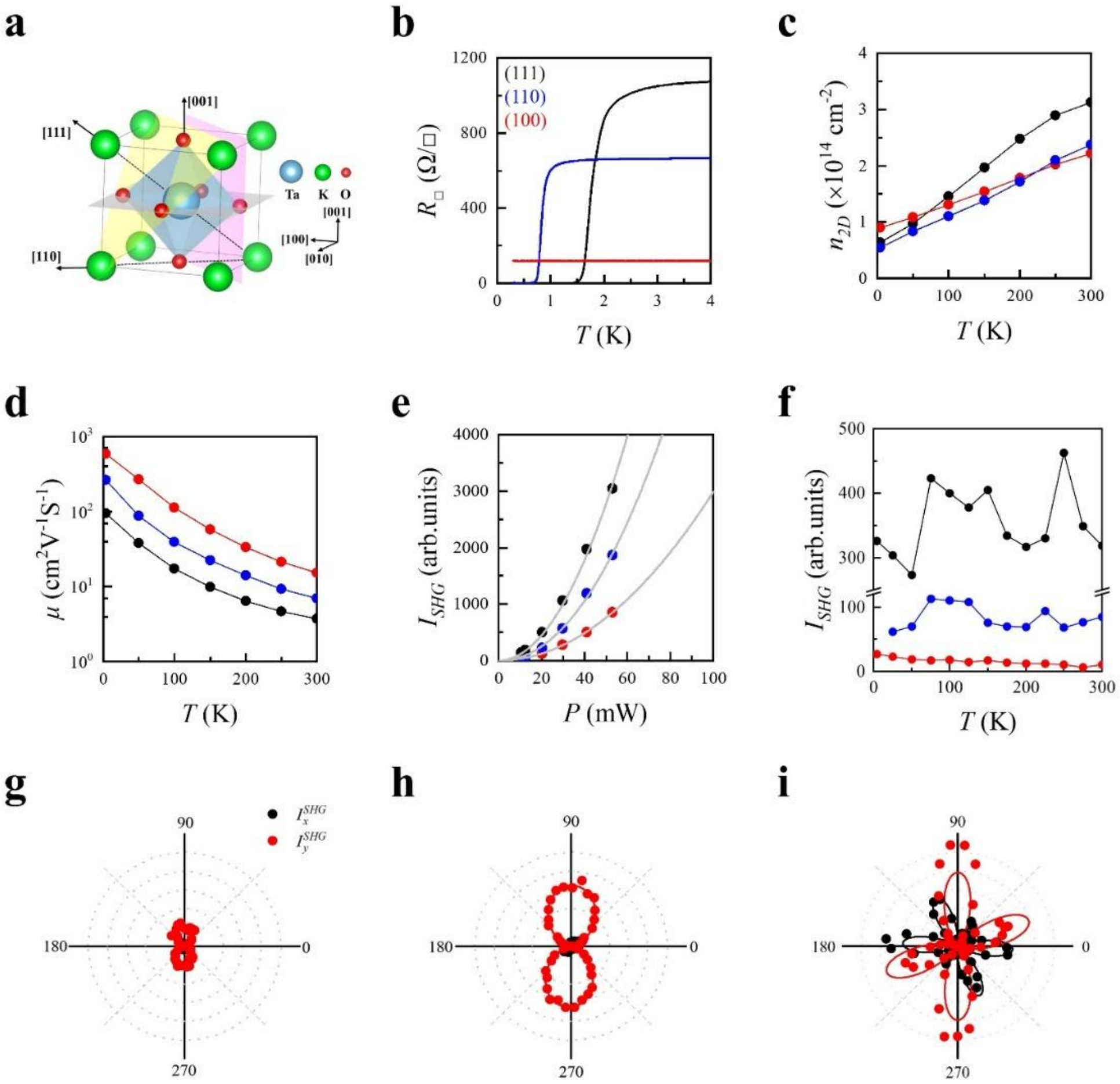

**Fig. 1 | Inversion-symmetry breaking revealed by SHG. a** Crystal structure of KTO with the (100), (110), and (111) planes highlighted. **b** Orientation-dependent superconductivity in LAO/KTO(111), LAO/KTO(110), and LAO/KTO(100), as revealed by the temperature dependence of the sheet resistance, $R(T)$. **c** and **d** Two-dimensional Hall carrier density, $n_{2D}$, and Hall mobility, $\mu$, for the three crystallographic orientations. **e** Room-temperature SHG intensity, $I_{SHG}$, as a function of incident laser power, $P$. The solid lines are quadratic fits to the data. **f** Temperature dependence of the SHG intensity, $I_{SHG}(T)$, showing a persistent SHG response from 300 K to 4 K. **g–i** Polarization-dependent SHG intensity for LAO/KTO(100), LAO/KTO(110), and LAO/KTO(111), respectively, measured at room temperature and plotted on a common radial scale. Black and red color symbols denote SHG signals measured with the polarization of the detected light along the $\boldsymbol{x}$ and $\boldsymbol{y}$ axes, respectively. Solid circles represent the experimental data, and solid lines are the best fits. The SHG responses are well fitted by polar point group $m$.

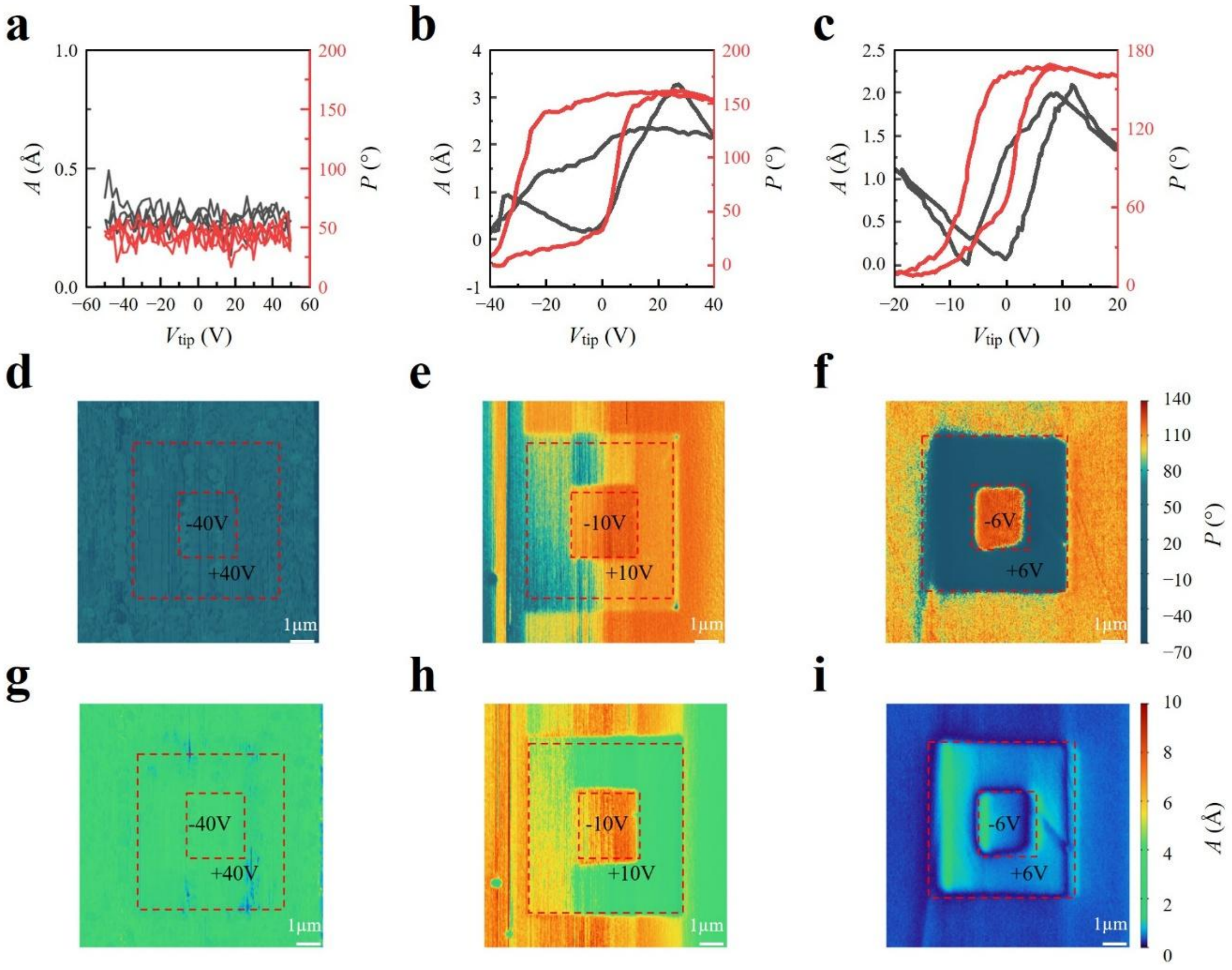

**Fig. 2 | Orientation-dependent PFM responses.** **a–c** Switching-spectroscopy PFM amplitude (grey) and phase (red) for LAO/KTO(100), LAO/KTO(110), and LAO/KTO(111), respectively. LAO/KTO(100) exhibit no discernible response, whereas LAO/KTO(110) and LAO/KTO(111) show characteristic butterfly-shaped amplitude loops accompanied by approximately 180° phase reversals. **d–f** PFM phase images acquired after domain writing on LAO/KTO(100), LAO/KTO(110), and LAO/KTO(111), respectively. **g–i** Corresponding PFM amplitude images. The outer and inner squares were written using opposite tip biases of ±40 V for LAO/KTO(100), ±10 V for LAO/KTO(110) and ±6 V for LAO/KTO(111), respectively. No discernible PFM contrast is observed in LAO/KTO(100), whereas clear domain contrast is evident in LAO/KTO(110) and LAO/KTO(111).

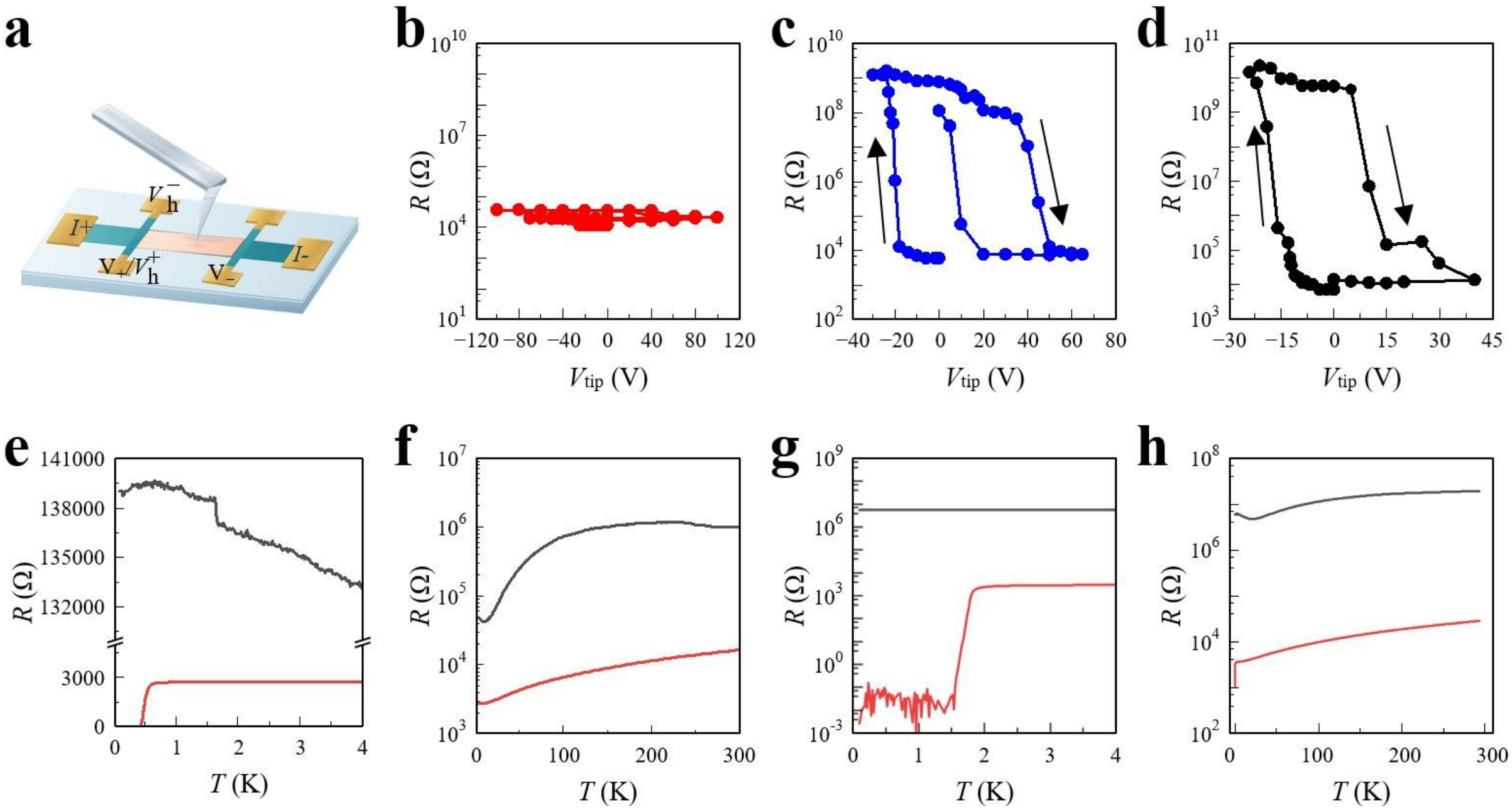

**Fig. 3 | Coupling between ferroelectric polarization and superconductivity.** **a** Schematic of the measurement protocol. A designated region of the Hall bar was scanned with a biased PFM tip to switch the underlying ferroelectric polarization. After each writing step, the four-terminal resistance was measured *in situ* while the tip bias was progressively ramped up and down. **b–d** Room-temperature resistance, $R$, as a function of the cyclic tip-bias sweep for LAO/KTO(100), LAO/KTO(110), and LAO/KTO(111), respectively. LAO/KTO(100) shows no discernable hysteresis up to approximately ±100 V, whereas LAO/KTO(110) and LAO/KTO(111) show pronounced hysteresis with distinct high- and low-resistance remanent states separated by nearly five orders of magnitude. Arrows indicate the bias-sweep direction. **e** and **f** Temperature dependence of resistance, $R(T)$, of LAO/KTO(110) in the remanent high- and low-resistance states, measured below e 4 K and f 300 K, respectively. **g** and **h** Corresponding $R(T)$ curves for the remanent high- and low-resistance states of LAO/KTO(111).

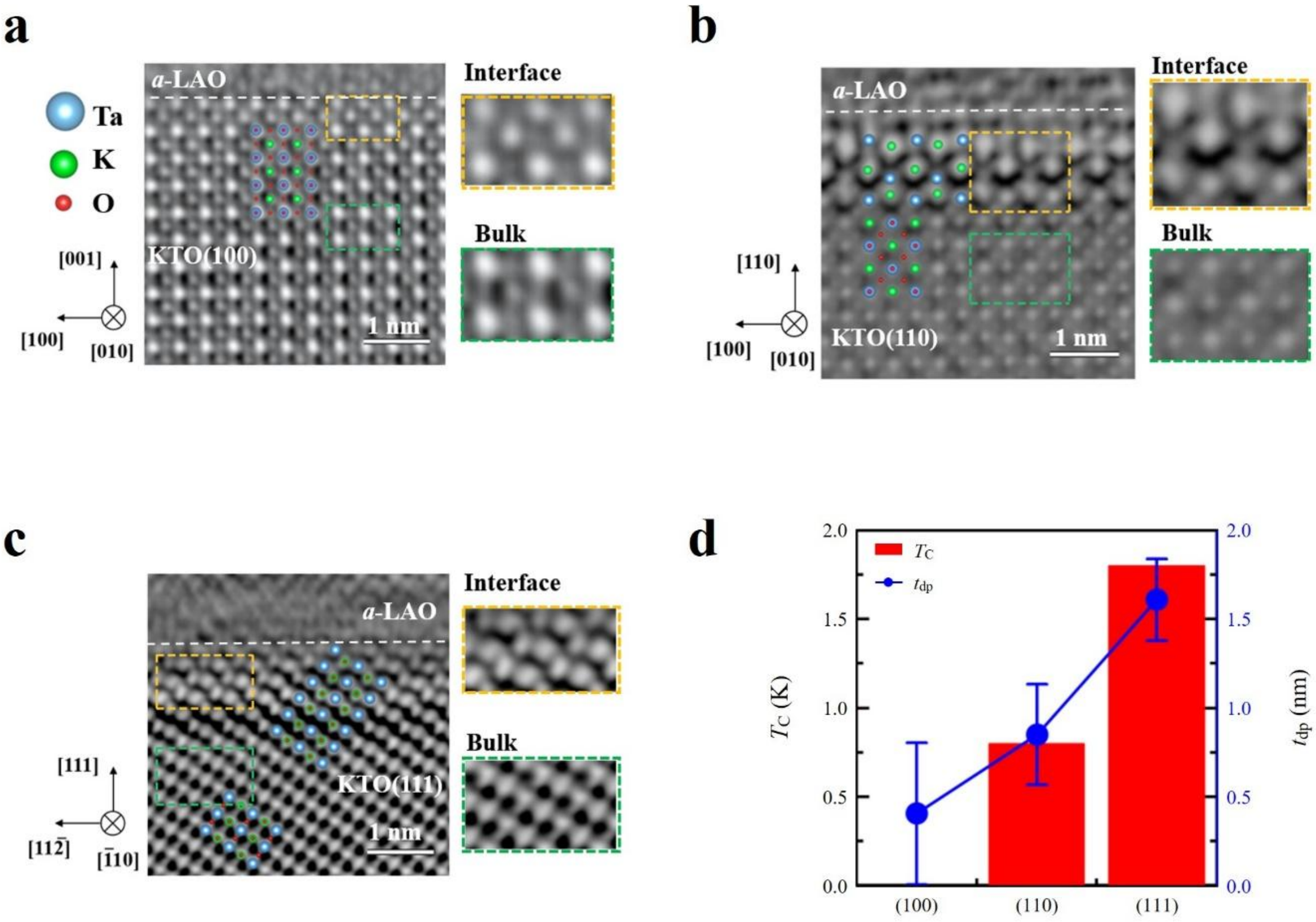

**Fig. 4 | Atomic displacements at the LAO/KTO interfaces.** **a–c** Atomic-resolution iDPC-STEM images of the LAO/KTO(100), LAO/KTO(110), and LAO/KTO(111) interfaces, respectively. Yellow and green dashed boxes indicate representative interface-adjacent and bulk-like KTO regions, respectively, which are enlarged to the right of each image. **d** Correlation between $t_{dp}$ and $T_c$ for three crystallographic orientations. Here, $t_{dp}$ denotes the thickness of the KTO layers with resolvable atomic displacements and is approximately 0.4, 0.9, and 1.6 nm for LAO/KTO(100), LAO/KTO(110), and LAO/KTO(111), respectively. Error bars represent the uncertainty in determining the boundary of the displaced layers. The connecting line is a guide to the eye.

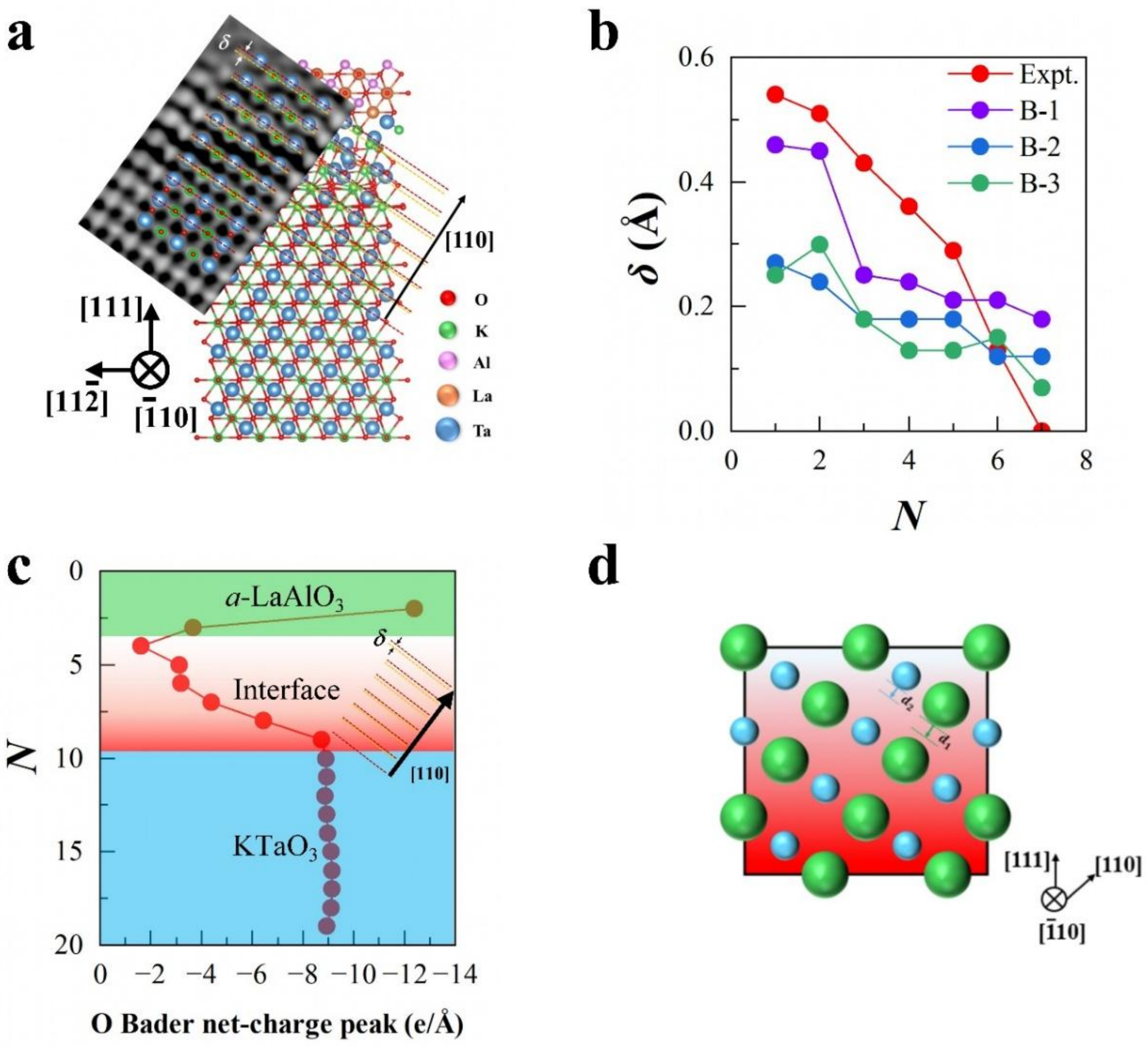

**Fig. 5 | First-principle calculation modeling the origin of atomic displacement.** a Calculated LAO/KTO(111) interface model comparing with the experimental STEM images. **b** DFT simulations for the atomic displacement, $\delta$, between K and Ta ions in three structural configurations with diverse oxygen arrangements. **c** Layer-resolved Bader charge distribution of oxygen atoms in B-1 configuration with distinct gradient at the LAO/KTO interface. **d** Schematic illustration of cation displacement behavior under a negative charge background (the displacements of K and Ta ions were denoted as $d_1$ and $d_2$, respectively).

**Supplementary Information**

# Orientation-dependent interfacial ferroelectricity coupled to superconductivity at $LaAlO_3/KTaO_3$ interfaces

M.D. Dong[1, 2, 3†], M. Qin[4†], J.D. Xu[5†], X.X. Yang[5], X.B. Cheng[1, 2, 3], Q.M. Chen[1, 2, 3], M. Zhang[4], X. Gu[5*], Y.W. Xie[4*], J. Wu[1, 2, 3*]

[1]*Department of Physics, School of Science, Westlake University, Hangzhou 310024, China*

[2]*Research Center for Industries of the Future, Westlake University, Hangzhou 310024, China*

[3]*Key Laboratory for Quantum Materials of Zhejiang Province, School of Science, Westlake University, Hangzhou, 310024, China*

[4]*School of Physics, Zhejiang University, Hangzhou 310027, China*

[5]*Department of Physics, School of Science, Ningbo University, Ningbo 315211, China*

[†]*These authors contributed equally to this work.*

[*]*Author to whom correspondence should be addressed: guxiao@nbu.edu.cn; ywxie@zju.edu.cn; wujie@westlake.edu.cn*

# Supplementary Methods

## Scanning transmission electron microscopy (STEM)

For LAO/KTO(100), EDS reveals an intermixing region at the interface with a thickness of approximately one atomic layer (Supplementary Fig. 1). The primary compositional change is the diffusion of La atoms into the KTO lattice. Concomitantly, oxygen K-edge EELS spectra indicate that the local oxygen electronic environment in the intermixing region differs from that in bulk KTO, likely reflecting the combined effects of cation interdiffusion and interfacial oxygen vacancies. We attempted the same measurements on LAO/KTO(110) and LAO/KTO(111); however, these samples became amorphous even under the lowest practical electron dose. We therefore do not make an orientation-dependent comparison of interdiffusion.

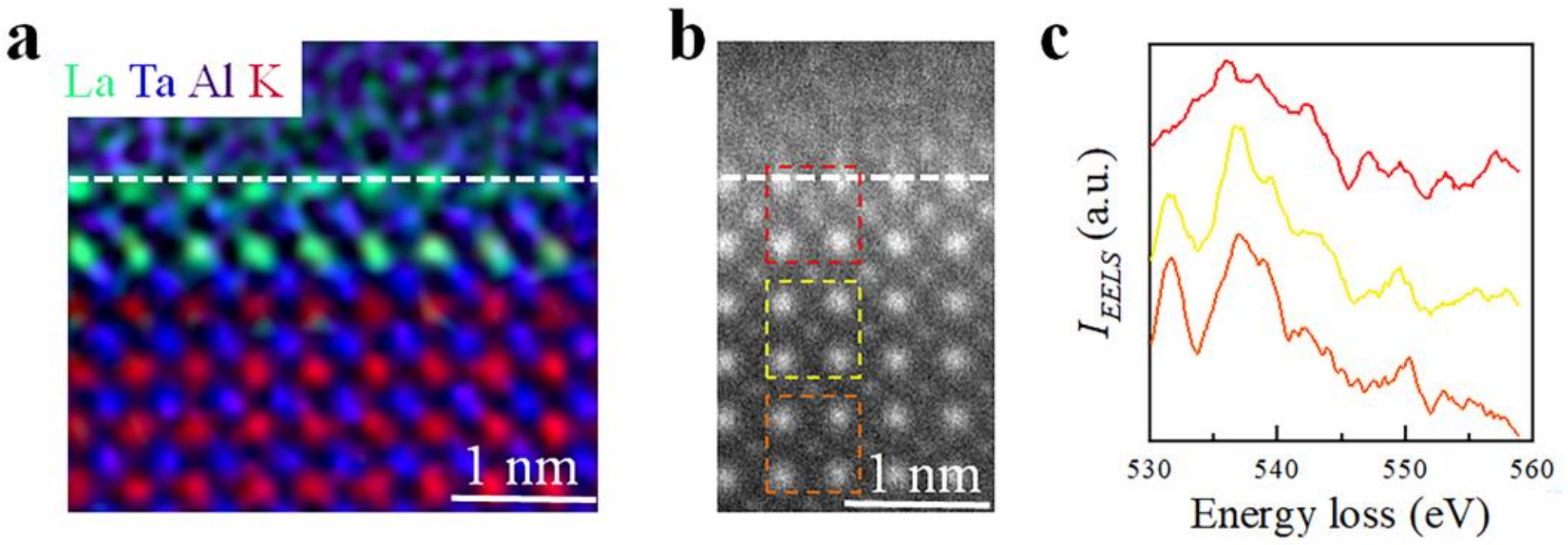

**Supplementary Fig. 1 | Chemical stoichiometry at the LAO/KTO(100) interface.** **a** Atomic-resolution EDS maps of La, Al, K, and Ta, revealing an intermixing region approximately one atomic layer thick. The interface position is indicated by the dashed line. **b** STEM image showing the regions selected for oxygen K-edge EELS measurements. **c** Corresponding EELS spectra acquired from the three regions indicated by the matching colors in panel b.

## Analysis of polarization-dependent SHG signals

The SHG responses are well described by a model based on the polar point group $m$. The $z$ axis is defined as normal to the interface, with the $yz$ plane serving as the mirror plane. The incident laser polarization makes an angle $\theta_q = \varphi - \varphi_{0,q}$ with the $x$ axis, where $\varphi$ is the optical polarization angle and $\varphi_{0,q}$ is the angular offset. Here, $q$ = 100, 110, or 111 denotes the crystallographic orientation of the interface. In our experimental configuration, the laser beam is incident normal to the sample surface, so the three components of the incident electric field are given by

$$[E_x, E_y, E_z] = E_0[\cos\theta_q, \sin\theta_q, 0].$$

The SHG tensor for point group $m$ is

$$d^{(q)} = \begin{bmatrix} 0 & 0 & 0 & 0 & d_{15}^{(q)} & d_{16}^{(q)} \\ d_{21}^{(q)} & d_{22}^{(q)} & d_{23}^{(q)} & d_{24}^{(q)} & 0 & 0 \\ d_{31}^{(q)} & d_{32}^{(q)} & d_{33}^{(q)} & d_{34}^{(q)} & 0 & 0 \end{bmatrix}.$$

Therefore, the power of the SHG signal is given by

$$P^{(q)}(2\omega) = 2\varepsilon_0 E_0^2 d^{(q)} \begin{bmatrix} \cos^2\theta_q \\ \sin^2\theta_q \\ 0 \\ 0 \\ 0 \\ 2\sin\theta_q\cos\theta_q \end{bmatrix} = 2\varepsilon_0 E_0^2 \begin{bmatrix} 2d_{16}^{(q)}\sin\theta_q\cos\theta_q \\ d_{21}^{(q)}\cos^2\theta_q + d_{22}^{(q)}\sin^2\theta_q \\ d_{31}^{(q)}\cos^2\theta_q + d_{32}^{(q)}\sin^2\theta_q \end{bmatrix}.$$

In our experimental configuration, the analyzer co-rotates with the incident laser polarization. The SHG polarization amplitudes measured with the analyzer’s polarization parallel and perpendicular to the incident polarization, $I_x^{(q)}$ and $I_y^{(q)}$, are $P_x^{(q)} \cos\theta_q + P_y^{(q)} \sin\theta_q$ and $-P_x^{(q)} \sin\theta_q + P_y^{(q)} \cos\theta_q$, respectively. The corresponding SHG intensities are given by

$$I_x^{(q)}(\varphi) = A_x^{(q)} \left| \left( d_{21}^{(q)} + 2d_{16}^{(q)} \right) \sin\theta_q \cos^2\theta_q + d_{22}^{(q)} \sin^3\theta_q \right|^2 + B_x^{(q)},$$

$$I_y^{(q)}(\varphi) = A_y^{(q)} \left| d_{21}^{(q)} \cos^3\theta_q + \left( d_{22}^{(q)} - 2d_{16}^{(q)} \right) \sin^2\theta_q \cos\theta_q \right|^2 + B_y^{(q)}.$$

Here $A_a^{(q)}$ is a coefficient, and $B_a^{(q)}$ is a constant background ($a = x, y$).

## Density functional theory (DFT) calculations

Twelve structural models were constructed for interface simulation. Four oxygen vacancy concentrations of 16.7%, 33%, 50%, and 66% were assigned to the LAO layer, defined as configuration types A, B, C, and D, respectively. For the six-layer KTO subsystem, three gradient vacancy distribution modes were established, in which the oxygen vacancy concentration rises layer-by-layer from initial values of 16.7%, 33%, and 50% to a maximum of 100%, corresponding to types 1, 2, and 3. Combining the above two situations, twelve configurations are labeled (A-1, A-2, A-3, B-1, B-2, B-3, C-1, C-2, C-3, D-1, D-2, and D-3). All twelve constructed structural models were fully geometrically relaxed, and their optimized configurations were systematically analyzed. The atomic displacement between K and Ta ions is denoted as $\delta$. Despite differences in the magnitude of $\delta$ values, the results consistently reveal local displacements of both K and Ta ions within the interfacial region.

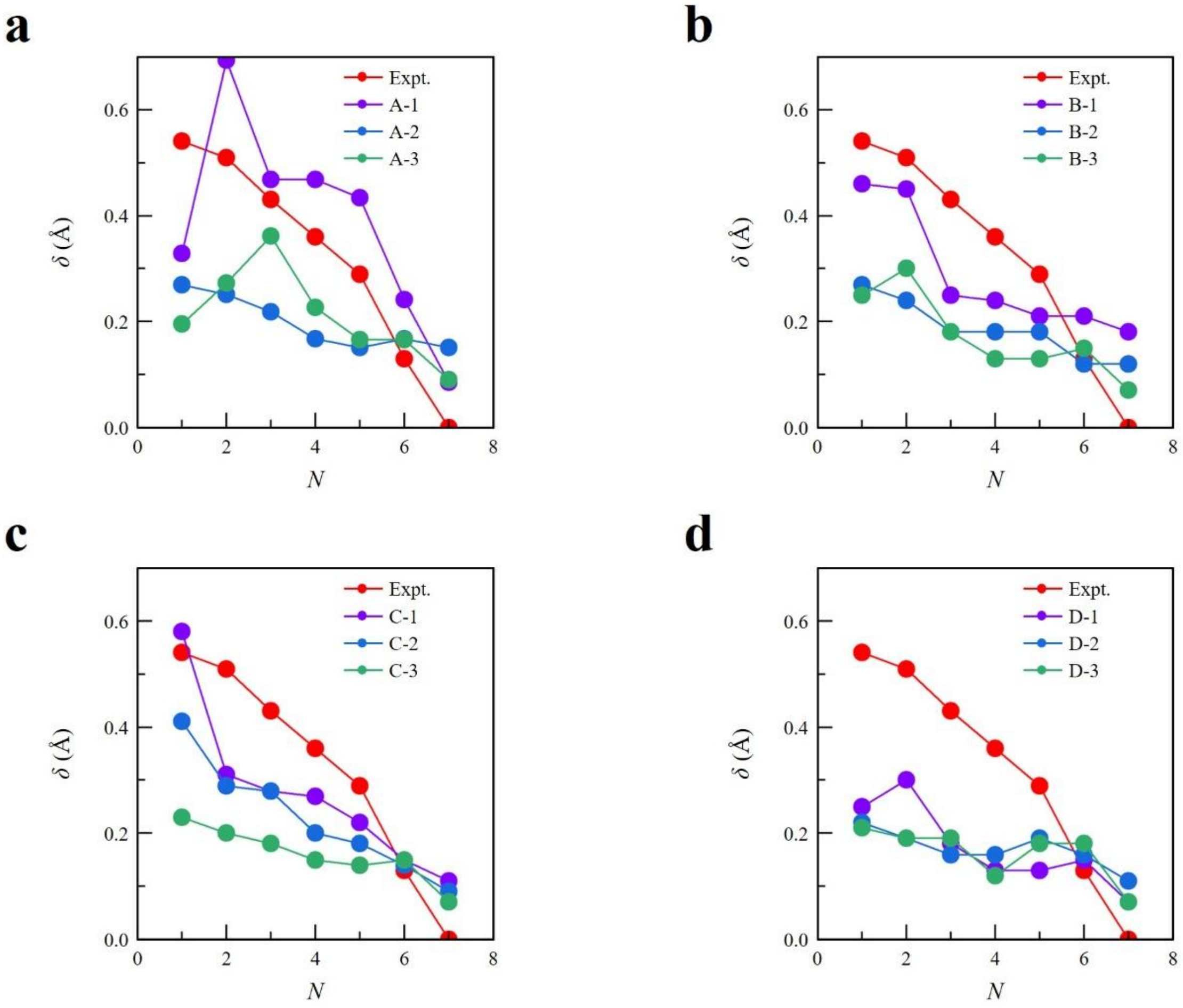

**Supplementary Fig. 2 | DFT calculations of K and Ta ionic displacement difference for twelve structural models, in comparison with experimental results.**